\PassOptionsToPackage{hypertexnames=false}{hyperref}
\documentclass[twocolumn]{aastex702}
\usepackage{amsmath,capt-of}
\usepackage{enumitem}
\defcitealias{PaperI}{Paper~I}
\newcommand{\mess}{\textit{MESS}}
\newcommand{\aE}{\alpha_{\mathrm E}}
\newcommand{\aS}{\alpha_{\rm sync}}
\newcommand{\aM}{\alpha_{\rm MESS}}
\newcommand{\unitv}{\mathrm{km\,s^{-1}}}
\newcommand{\tauaff}{School of Physics and Astronomy, Faculty of Exact Sciences, Tel Aviv University, Tel Aviv 69978, Israel}
 
\shorttitle{Contact binaries in the $\alpha$--$q$ plane}
\shortauthors{Nachmani, Mazeh, \& Faigler}
 
\begin{document}
 
\title{MESS--LAMOST. II. Contact Binaries in the Flux-Ratio\,--\,Mass-Ratio Plane}
\author[gname=Gil,sname=Nachmani]{Gil Nachmani}
\affiliation{\tauaff}
\email[show]{gilnachmani@mail.tau.ac.il}
\author[gname=Tsevi,sname=Mazeh]{Tsevi Mazeh}
\affiliation{\tauaff}
\email{mazeh@tauex.tau.ac.il}
\author[gname=Simchon,sname=Faigler]{Simchon Faigler}
\affiliation{\tauaff}
\email{simchonf@mail.tau.ac.il}
 
\begin{abstract}
In a previous paper we identified 1,237 double-lined spectroscopic binaries (SB2s) in LAMOST DR11 spectra and derived their mass ratios, $q$, and their red-arm flux ratios, $\alpha$, without orbital solutions, since the data usually have too few epochs to determine the orbital periods. The $\alpha$--$q$ diagram revealed two distinct branches: a lower branch, as expected for detached main-sequence pairs, and a surprising upper branch, where $\alpha\simeq q$. Here we interpret the upper branch as the locus of contact binaries (CBs), since for lobe-filling stars of similar surface brightness Roche geometry predicts $\alpha\simeq q^{0.92}$. All 31 CBs in the sample previously identified by their photometric modulation lie on or above the upper branch. Assuming circular orbits and synchronous stellar spins aligned with the orbit, we compare the measured flux ratio with two period-free estimates of it, one from Eggleton's Roche-lobe radii and one from the ratio of the projected rotational velocities. A third diagnostic is the combined filling factor of the two stars, derived from these velocities and estimates of the radial-velocity (RV) amplitudes. Most known CBs occupy a compact region of the resulting diagnostic space. We expect to find additional CBs among the 44 SB2s in this
region that lack a contact classification in the VSX and ASAS-SN
photometric catalogs. 

\end{abstract}
 
\section{Introduction}\label{sec:intro}

In a previous paper (\hyperlink{cite.PaperI}{Nachmani, Mazeh, \& Faigler} \citeyear{PaperI}, hereafter \citetalias{PaperI}), we applied the Multi-Epoch Spectroscopic Solver (\mess{}; \hyperlink{cite.MESSmethod}{Nachmani, Faigler, \& Mazeh} \citeyear{MESSmethod}) to the red-arm spectra of the LAMOST DR11 medium-resolution survey \citep{Cui,Liu}. For each double-lined spectroscopic binary (SB2), our catalog gives the two best-fitting stellar templates, with their temperatures, surface gravities, common metallicity, and projected rotational velocities, together with the red-arm flux ratio $\alpha$ and the radial velocities (RVs) of both stars at each visit. The analysis was based on the coadded spectrum per visit, which combined three short exposures. Through the Wilson relation \citep{Wilson}, the paired RVs both identify the SB2 systems and yield the mass ratio $q$ without requiring an orbital solution or a period. Other studies have identified SB2s in the same survey \citep{Kovalev2024} and derived orbits for those with enough epochs \citep{Guo2025}.

\begin{figure*}[t!]
\centering
\includegraphics[width=.90\textwidth]{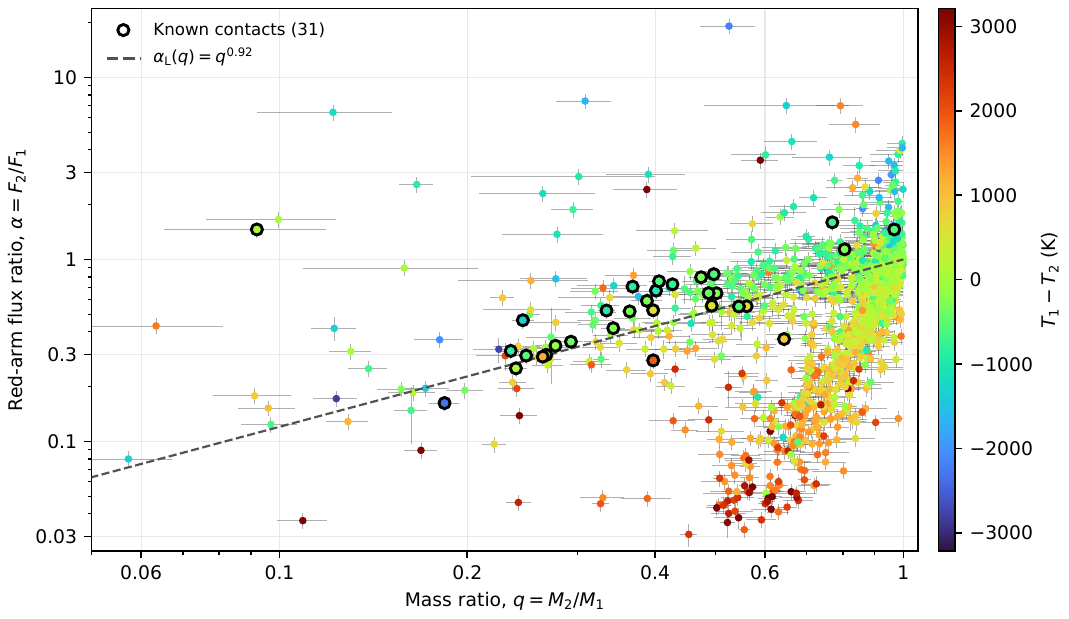}
\caption{Red-arm flux ratio versus mass ratio for the \citetalias{PaperI} sample. Color gives the template temperature difference. Black rings mark the known CBs. Gray bars show the uncertainties, with floors of 0.01 in mass ratio and 10\% in flux ratio. The dashed curve gives $q^{0.92}$ (Section~\ref{sec:roche}).}\label{fig:massflux}
\end{figure*}

\citetalias{PaperI} found that the SB2s form two distinct branches in the flux-ratio\,--\,mass-ratio diagram, shown again in Figure~\ref{fig:massflux} and colored by the temperature difference between the two templates. On the lower branch, the secondary fades steeply with decreasing mass, as expected for detached main-sequence stars \citep{Eker}. The upper branch was a surprise. There the flux ratio roughly equals the mass ratio, and the two stars often have similar temperatures.

For stars of similar temperature, the flux ratio follows the ratio of their projected areas. A flux ratio that tracks the mass ratio therefore suggests a radius ratio set by the mass ratio. This is exactly the case in a contact binary (CB). The two stars in such systems  share a surface of constant gravitational and centrifugal potential, and the mass ratio sets the relative sizes of their Roche lobes. The upper branch may therefore consist of CBs, and this paper tests that interpretation.

A first test comes from the CBs already known in the sample. The AAVSO International Variable Star Index \citep[VSX]{VSX} and the All-Sky Automated Survey for Supernovae \citep[ASAS-SN]{ASASSN,Jayasinghe2021} classify 31 of the 1,237 SB2s as CBs (hereafter known CBs), based on their photometric modulation, all with periods shorter than 0.78~d. These classifications are independent of our spectra, and Figure~\ref{fig:massflux} marks the 31 systems with black rings.

Every known CB in the sample lies on the upper branch or above it. The separation is clearest at intermediate mass ratios; near equal masses the two branches merge, and the flux ratio alone says little about the geometry. One known CB, LAMOST J161216.23$+$431631.4, lies well above the upper branch, showing how far the red light of an individual system can depart from the area-ratio expectation.

CBs are usually discovered photometrically, through their short periods and continuous light variations \citep{Rucinski1993,Jayasinghe2020}, most easily when the stars eclipse. At low inclinations, the eclipses disappear, and the changing aspect of the distorted stars produces only a weak signal, so some CBs fall below a survey's detection threshold \citep{RucinskiAmplitude}. Combining photometry with spectroscopy helps: \citet{WuCB} searched for CBs using TESS \citep{TESS} light curves together with large RV variations in LAMOST spectra. Here we go beyond the location of CBs in the flux-ratio\,--\,mass-ratio plane and propose two additional spectroscopic properties that can identify additional CB candidates from their spectra alone.

The physics of contact makes the flux ratio especially informative. Energy flowing through the common envelope keeps the surface temperatures of the two stars similar despite their unequal masses \citep{LucyA,LucyB,Flannery,Fabry}. The less massive star can therefore shine far more brightly than an isolated star of the same mass, and the flux ratio at a known mass ratio directly tests this energy exchange. CBs are also a key stage in the evolution of close low-mass binaries. They are the most abundant interacting binaries \citep{Webbink2003}, and they probably form when detached binaries lose angular momentum through magnetized winds over several gigayears \citep{Stepien2006}. In contact, angular-momentum loss and mass transfer to the primary continue until the binary becomes tidally unstable below a minimum mass ratio \citep{Rasio1995}, and the two stars merge. Stellar mergers are observed as common optical transients across the Galaxy \citep{Kochanek2014}, and they likely produce a substantial fraction of the blue stragglers in old open clusters \citep{Andronov2006}. V1309~Sco captures the final stages of coalescence directly: a CB whose orbital period shortened and whose light curve evolved in the years before its outburst \citep{Tylenda}.

Equal surface brightness turns the flux ratio into an area ratio. For stars that just fill their lobes, the classical approximation $R_2/R_1\simeq q^{0.46}$ \citep{Kuiper,LucyA} then gives $\alpha\simeq q^{0.92}$ \citep{LucyB}, the dashed line in Figure~\ref{fig:massflux}. This relation has become a standard reference for CBs \citep{Csizmadia,Jiang,Sun2020,Kandulapati}. Observed systems nevertheless scatter substantially about it \citep{Csizmadia}, partly because in deeper contact the area ratio also depends on the degree of contact \citep{Mochnacki}. The more accurate approximation of \citet{Eggleton} gives each lobe radius in units of the orbital separation. Here we introduce the resulting lobe-area ratio, $\aE$ (Section~\ref{sec:roche}), as a refined flux-ratio predictor: it tracks $q^{0.92}$ for $q\gtrsim0.2$ but exceeds this relation at lower mass ratios. The same lobe radii also allow us to assess how fully each star fills its lobe (Section~\ref{sec:fill}).

The spectra carry more information than the flux and mass ratios alone. If the orbit is circular and the stellar spins are synchronized and aligned with the orbital motion, a CB rotates like a single solid body, yielding two additional spectroscopic relations. First, the ratio of the two projected rotational velocities equals the radius ratio, so the line widths provide a second estimate of the flux ratio. Second, dividing each projected rotational velocity by the sum of the two RV semi-amplitudes yields that star's radius in units of the orbital separation. The same orbital inclination factor enters both velocities and cancels, even in non-eclipsing systems. We combine these relations into three period-free diagnostics: (i) the measured flux ratio relative to its Roche-lobe mass-ratio estimate, (ii) the measured flux ratio relative to its rotational estimate, and (iii) the combined filling factor of the two stars.

Section~\ref{sec:diag} derives the three diagnostics and examines, in Section~\ref{sec:singles}, how coadding the spectra affects them. In Section~\ref{sec:three} we use these diagnostics to define the parameter region occupied by most CBs in the catalog, select unclassified SB2s within this region as CB candidates, and model three examples with their TESS light curves. Section~\ref{sec:summary} summarizes our results and discusses their implications for the evolution of close binaries.

\section{Period-free spectroscopic diagnostics}\label{sec:diag}
 
We now turn the links described in Section~\ref{sec:intro} into three period-free quantities:
\begin{itemize}
\item the measured red-arm flux ratio relative to its Roche-lobe estimate, $\aM/\aE$ (Section~\ref{sec:roche});
\item the measured red-arm flux ratio relative to its rotational estimate, $\aM/\aS$ (Section~\ref{sec:rot});
\item the combined filling factor of the two stars, $f_1+f_2$, which measures how fully they fill their lobes (Section~\ref{sec:fill}).
\end{itemize}
 
We label the more massive star component~1. Let $M_j$, $R_j$, and $F_j$ be the mass, volume-equivalent radius, and red-arm flux (6300--6800~\AA) of component $j=1,2$. The mass ratio is $q=M_2/M_1\leq1$, and the measured red-arm flux ratio is $\aM=F_2/F_1$, which can exceed unity. If $v_1$ and $v_2$ are simultaneous component RVs and $\gamma$ is the systemic velocity, conservation of momentum gives
\begin{equation}
v_1-\gamma=-q(v_2-\gamma).
\label{eq:wilson}
\end{equation}
A straight-line fit to the paired velocities therefore yields $q$ and $\gamma$ without an ephemeris \citep{Wilson}, as done for all SB2s in \citetalias{PaperI}. The mass ratio sets the Roche-lobe sizes in $\aE$ and $f_1+f_2$, and $\gamma$ is the reference velocity for the period-free amplitude estimates of Equation~\eqref{eq:k}.
 
\subsection{The Roche-lobe estimate of the flux ratio}\label{sec:roche}

Let $a$ be the separation of the stars in a circular orbit. In units of $a$, the volume-equivalent radius of the inner critical lobe is approximately \citep{Eggleton}
\begin{equation}
r_{\rm L}(x)=\frac{0.49x^{2/3}}{0.6x^{2/3}+\ln(1+x^{1/3})},
\label{eq:eg}
\end{equation}
where $x$ is the mass of the star whose lobe is required divided by the mass of its companion. Thus $r_1=r_{\rm L}(1/q)$ and $r_2=r_{\rm L}(q)$. A spherical star of radius $R_j$ and mean surface brightness $S_j$ in the band contributes an out-of-eclipse flux proportional to $S_jR_j^2$. If both stars just fill their lobes and have equal surface brightness, the flux ratio is simply the ratio of the lobe areas,
\begin{equation}
\aE(q)=\left(\frac{r_2}{r_1}\right)^2=\left[\frac{r_{\rm L}(q)}{r_{\rm L}(1/q)}\right]^2.
\label{eq:ae}
\end{equation}
The classical approximation $r_2/r_1\simeq q^{0.46}$ gives the reference curve $\alpha_{\rm L}=q^{0.92}$ in Figure~\ref{fig:massflux} \citep{Kuiper,LucyA,LucyB}. 
All our numerical diagnostics use Equation~\eqref{eq:ae} instead. The two agree to within 3\% for $q\geq0.2$, but $\aE$ increasingly exceeds $q^{0.92}$ at lower mass ratios. Both expressions refer to the inner lobes, that is, to stars that just fill their Roche lobes. 
In deeper contact, the common surface lies between the inner and outer critical equipotentials, and the area of each star also depends on its value \citep{Mochnacki}. Most CBs, however, are in shallow contact, close to the inner critical surface \citep{Li2024,Poro2026}. Even then, where the radii follow the lobe relation closely, a difference in surface brightness between the stars changes the red-arm flux ratio \citep{Csizmadia,Jiang,PestaPejcha}.
 
\subsection{The rotational estimate of the flux ratio}\label{sec:rot}
The rotational broadening of the lines \citep{Gray} gives the projected equatorial rotational velocities $u_j=(v\sin i)_j$, where $i$ is the orbital inclination. If the spins are aligned with the orbital axis and both stars rotate synchronously with the orbital period $P$, then $u_j=2\pi R_j\sin i/P$ for spherical stars. The ratio of the two rotational velocities is then simply the radius ratio $R_2/R_1$, independent of both $P$ and $i$. For equal surface brightness, the flux ratio is the ratio of the stellar areas, which gives a second estimate,
\begin{equation}
\aS=\left(\frac{R_2}{R_1}\right)^2=\left(\frac{u_2}{u_1}\right)^2=\left[\frac{(v\sin i)_2}{(v\sin i)_1}\right]^2 .
\label{eq:sync}
\end{equation}
Equations~\eqref{eq:ae} and \eqref{eq:sync} thus compare two area ratios: that of the inner lobes, set by $q$, and that of the stars themselves, measured from the line widths. In practice, the lines of a Roche-distorted, gravity-darkened star can weight the approaching and receding limbs differently. Fitting their widths with a spherical template therefore adds scatter beyond that from real differences in surface brightness \citep{Shahbaz,OroszHauschildt,Rucinski}.
 
\subsection{How fully the stars fill their lobes}\label{sec:fill}
Rotation also tells us the size of each star relative to the orbit. For a circular orbit, the positive RV semi-amplitudes $K_1$ and $K_2$ obey $K_1+K_2=2\pi a\sin i/P$. Dividing $u_j$ by this sum gives $R_j/a$, and dividing again by $r_j$ gives the radius filling factor $f_j$. For each star and for their sum,
\begin{equation}
\begin{split}
f_j&=\frac{R_j}{a\,r_j}\simeq\frac{u_j}{(K_1+K_2)\,r_j},\\
f_1+f_2&\simeq\frac{1}{K_1+K_2}\left[\frac{(v\sin i)_1}{r_{\rm L}(1/q)}+\frac{(v\sin i)_2}{r_{\rm L}(q)}\right].
\end{split}
\label{eq:fill}
\end{equation}
The sum needs only the two line widths, the two velocity amplitudes, and the mass ratio. Stars that just fill their inner critical lobes have $f_1+f_2=2$ by definition, and a common surface beyond the inner lobes gives a larger sum. These radius ratios differ from the potential-based degree of contact used in light-curve models.
 
Without a period, we estimate the velocity scale from the RVs themselves. For a circular orbit with phase angle $\theta$, $|v_j-\gamma|=K_j|\sin\theta|$, and the mean of $|\sin\theta|$ over an orbit is $2/\pi$. For $n$ epochs with velocities $v_{j,m}$, our period-free estimator is therefore
\begin{equation}
\widehat K_j=\frac{\pi}{2n}\sum_{m=1}^{n}|v_{j,m}-\gamma|.
\label{eq:k}
\end{equation}
Its expectation equals $K_j$ for exact velocities, known $\gamma$, and epochs spread uniformly in phase. Epochs concentrated near conjunction underestimate the amplitude, while noise near $\gamma$ or a preference for well-separated lines can raise it. Because the two stars are observed at the same phases, their amplitude estimates share the same sampling errors. To obtain a period-free estimate of $f_1+f_2$, we use $\widehat K_j$ in place of $K_j$ in Equation~\eqref{eq:fill}.
 
\begin{figure*}[t!]
\centering
\includegraphics[width=.8\textwidth]{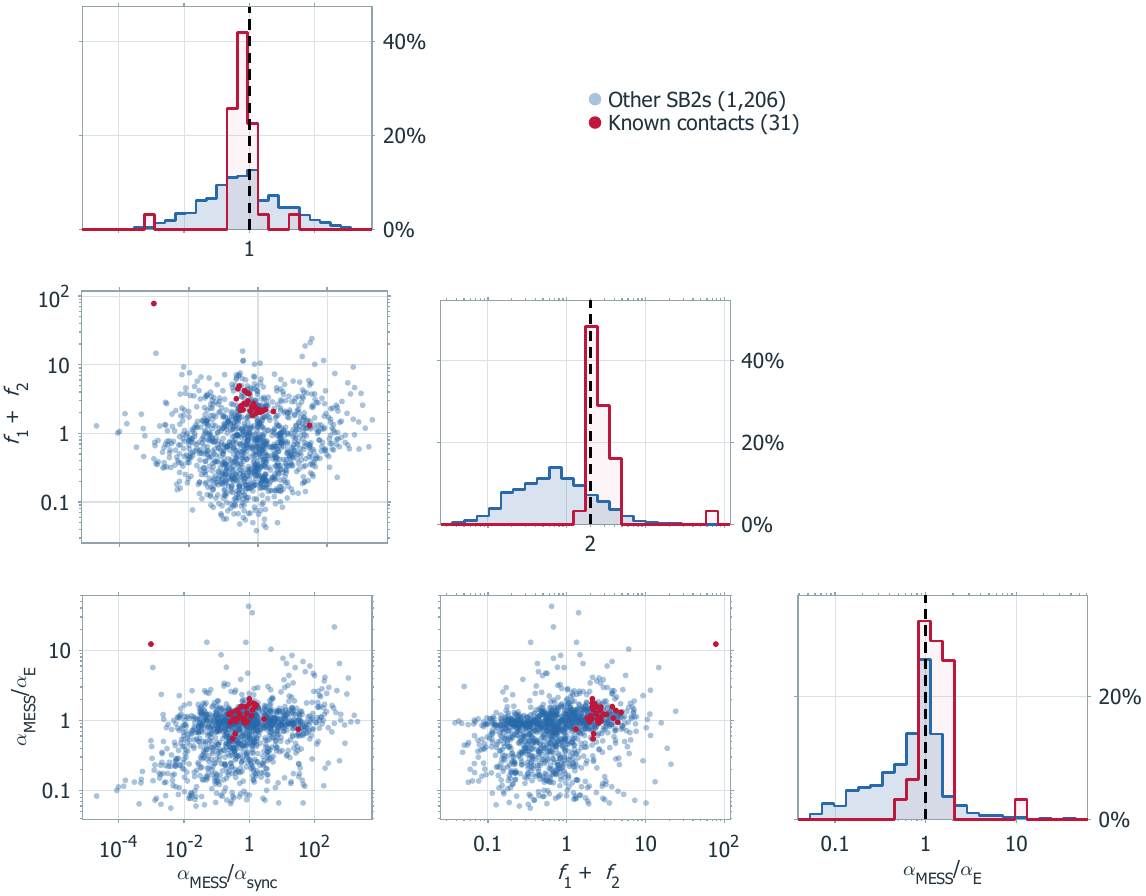}
\caption{Period-free quantities from the coadded spectra for the known CBs (red) and the other SB2s (blue). Histograms give percentages within each group. Black dashed lines mark $\aM/\aS=1$, $f_1+f_2=2$, and $\aM/\aE=1$ in the respective histograms. The 44 SB2s of Table~\ref{tab:contact44}, including the three modeled examples, are among the blue points.}\label{fig:corner}
 
\end{figure*}
 
\subsection{Where the known contact binaries reside}
For spherical stars with aligned, synchronous rotation, the measured red-arm flux ratio is $\aM=(S_2/S_1)(R_2/R_1)^2$. Dividing it by $\aS$ and $\aE$ (Equations~\eqref{eq:sync} and \eqref{eq:ae}) shows what the two flux-ratio diagnostics measure,
\begin{equation}
\frac{\aM}{\aS}=\frac{S_2}{S_1},\qquad \frac{\aM}{\aE}=\frac{S_2}{S_1}\left(\frac{f_2}{f_1}\right)^2 .
\label{eq:meaning}
\end{equation}
In this idealized limit, the first is the surface-brightness ratio. The second also depends on how fully each star fills its lobe.
 
Figure~\ref{fig:corner} shows the three quantities for the whole sample. Most known CBs occupy a compact region. Their exact diagnostic values require caution: orbital motion during an exposure and spherical-template fits to distorted stars can bias the inferred flux ratios and projected rotational velocities. In particular, $\aM/\aS$ generally falls below the ratio $S_2/S_1$ expected from the two fitted template temperatures, with spectral coadding apparently contributing to the discrepancy (Section~\ref{sec:singles}). The three quantities share measured inputs and are therefore not fully independent.
 
\subsection{Coadded spectra versus individual exposures}\label{sec:singles}
 
The use of coadded spectra in \citetalias{PaperI} brings out the weaker spectrum, but each one combines light received while the stars moved along their orbits. Even a single exposure averages over a short arc of the orbit. Let $\Delta t$ be its duration, $t$ the time from its midpoint, and $\phi_c$ the orbital phase angle at the midpoint. For a uniformly weighted exposure of a circular orbit, the mean line-of-sight velocity $\bar v_j$ is
\begin{align}
\bar v_j-\gamma
 &=\frac{s_jK_j}{\Delta t}\int_{-\Delta t/2}^{\Delta t/2}
       \sin(\phi_c+2\pi t/P)\,dt \notag\\
 &=s_jK_j\sin\phi_c\,
       \frac{\sin(\pi\Delta t/P)}{\pi\Delta t/P},
\label{eq:smear}
\end{align}
where $s_1=+1$ and $s_2=-1$ set the phase convention. The last factor shrinks the velocity excursion of the line centroid. The spread of velocities within the exposure also broadens the line. To first order this spread is $|dv_j/dt|\,\Delta t=(2\pi K_j\Delta t/P)\,|\cos\phi_c|$. It vanishes at quadrature, where the velocity turns around, and peaks at conjunction, where the velocity crosses $\gamma$ and the lines of the two stars also blend. Smearing matters in phase-resolved spectroscopy \citep{WatsonDhillon} and in measurements of rotational broadening from LAMOST spectra \citep{WangSmear}.
 
In a coadded spectrum, the timing and weights of the exposures also set the spread of line velocities. Because \mess{} fits the blended spectrum with two shifted templates \citep{TODCOR}, whether a fitted RV, $v\sin i$, or flux ratio goes up or down depends on the phases and on how the lines blend.
 
To measure the net effect of coadding the spectra, we reran \mess{} on the individual exposures of the known CBs. We refitted $\alpha$, both projected rotational velocities, and the RVs, for which spectral coadding can affect the results in very short-period systems, and kept the temperatures, surface gravities, common metallicity, and component labels from the coadded-spectra analysis. The single-exposure fits failed to converge for 15 of the 31 systems, leaving 16 for the comparison with the coadded spectra. 

For the RV amplitudes, projected rotational velocities, and $\alpha$, the median ratio of the coadded-spectra value to the single-exposure value is close to unity, though individual ratios differ from unity by tens of percent. The primary RV amplitude shows no median offset between the two analyses. The secondary typically has a modestly smaller RV amplitude and broader lines in the coadded spectra, consistent with smearing. Single exposures generally reduce, but do not eliminate, the discrepancy between $\aM/\aS$ and the template-based surface-brightness ratio.

The RVs from the coadded spectra scatter less about the Wilson line than the single-exposure RVs. Section~\ref{sec:three} compares both sets of RVs for three CB systems.
 
\section{New contact binary candidates}\label{sec:three}
 
Most known CBs of the LAMOST SB2 sample are concentrated in a small volume of the three logarithmic coordinates of Figure~\ref{fig:corner}, while the other SB2s spread over a much wider range. To find binaries with similar spectroscopic signatures in all three dimensions, we searched for the axis-aligned box of smallest volume that contains 90\% of the known CBs (hereafter the known-CB box). This box holds only 72 of the 1,237 SB2s, about 6\% of the catalog. Besides 28 of the 31 known CBs, it contains 44 SB2s with no CB classification in VSX or ASAS-SN. Table~\ref{tab:contact44} in Appendix~\ref{app:contact44} lists these systems with their Wilson mass ratios, red-arm flux ratios, and the three diagnostics of Figure~\ref{fig:corner}, all from the coadded LAMOST spectra, and gives the bounds of the box in its caption.

We analyzed the TESS photometry of all of them and present three here as examples: LAMOST J230446.77$+$330337.1, LAMOST J141145.58$+$445925.8, and LAMOST J104048.12$+$381156.0 (hereafter J230446, J141145, and J104048). We chose these three because, of the 44, their TESS light curves \citep{TESS} and RVs give the clearest fits consistent with being CBs.
 
\begin{figure*}[t!]
\centering
\includegraphics[width=\textwidth]{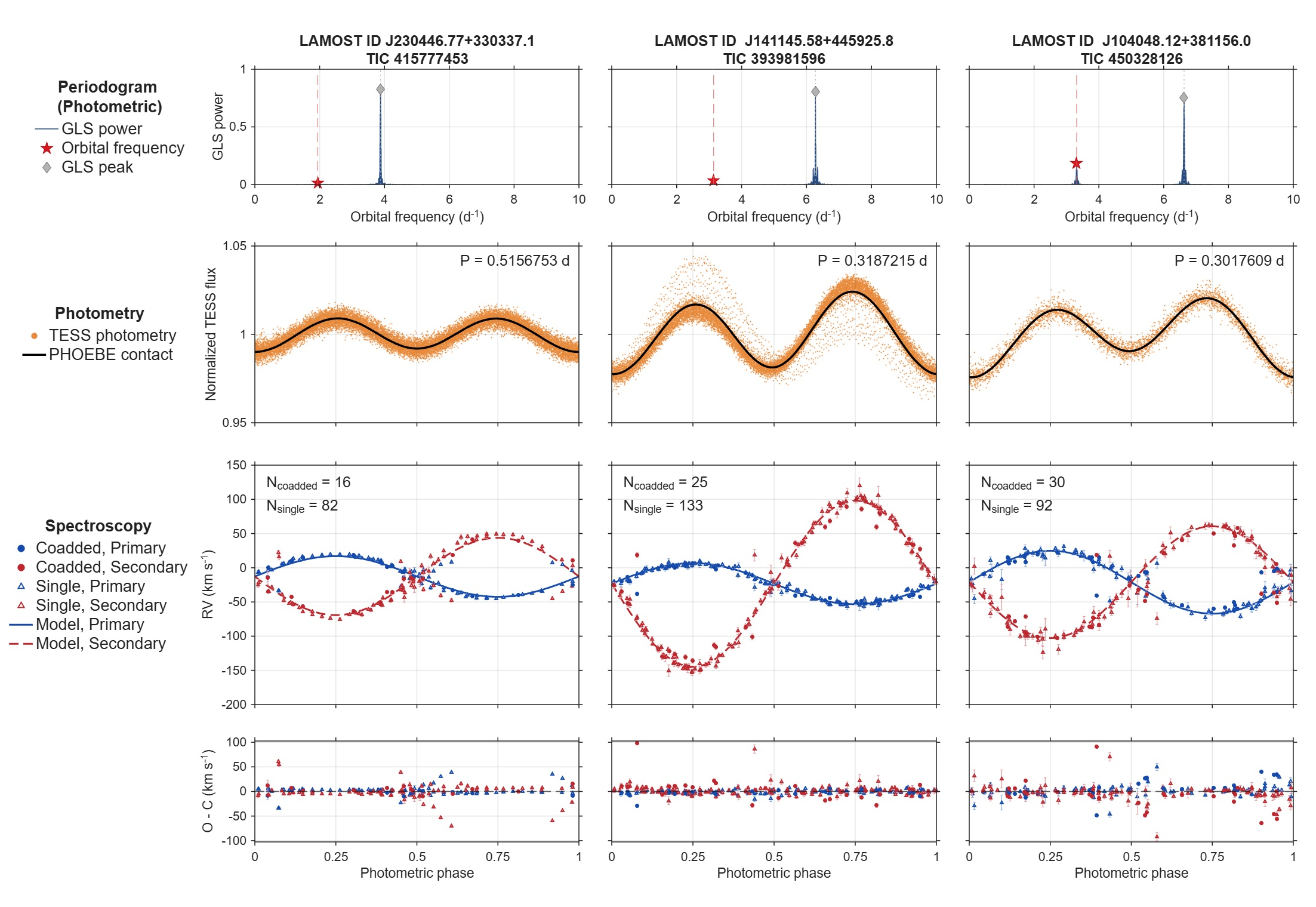}
\caption{TESS periodograms and folded light curves for the three example candidates, with the \mess{} velocities and residuals below. Black curves show the PHOEBE contact-model light curves. The RV panels include single exposures and coadded spectra.}\label{fig:three}
 
\end{figure*}

Each light curve has two maxima per orbit, as is typical for CBs, so its strongest generalized Lomb--Scargle peak \citep{GLS} lies near twice the orbital frequency. Figure~\ref{fig:three} shows the light and velocity curves folded on the resulting periods.
 
\subsection{Contact binary models}

We modeled each system with PHOEBE~2 \citep{PHOEBE}, fitting the TESS fluxes and the single-exposure RVs jointly. The models assume circular orbits and aligned, synchronous rotation, fix the primary temperature and common metallicity at their template values, and are integrated over each exposure. We fitted the period, mass ratio, velocity amplitudes, systemic velocity, inclination, secondary temperature, common surface potential, and one flux scale per TESS sector. The unequal maxima of J141145 and J104048 are best fitted with a cool equatorial spot on the secondary, at 90\% of the local temperature, whereas J230446 needs no stellar spot. In J141145 the brighter maximum switches sides between TESS sectors, so this spot is only one of several possible surface patterns \citep{Knote}.

The models closely reproduce the \mess{} measurements: their mass ratios agree with the single-exposure Wilson values to within 0.01, and their velocity amplitudes agree to within $1\,\unitv$ with circular fits of the same RVs at the TESS periods. The RVs from the coadded spectra, which did not enter the fits, mostly follow the same curves (Figure~\ref{fig:three}). The single-exposure \mess{} diagnostics fall inside the known-CB box, but their filling-factor sums exceed the model values, mainly because the measured $v\sin i$ of each secondary is larger than in the model, possibly because spherical templates are fitted to distorted stars.

Detached and semi-detached models, each with no spot or a spot on either star, fit the same data less well. By the Akaike and Bayesian information criteria \citep{Akaike,Schwarz}, the contact model is clearly preferred for J141145 and J104048, but only marginally over a semi-detached fit for J230446.

All three contact fits have low inclinations, $14^\circ$--$26^\circ$, without eclipses, and the light curves show only weak, smooth modulation (Figure~\ref{fig:three}). Such modulation is easily missed or misclassified in ground-based surveys \citep{RucinskiAmplitude}, which may explain why VSX and ASAS-SN do not list these systems as CBs.
 
\section{Summary and Discussion}\label{sec:summary}
 
All known CBs in the sample lie on or above the upper branch of the flux-ratio\,--\,mass-ratio diagram, which supports reading this branch as the locus of CBs. At a given mass ratio, a CB secondary can supply much more red light than a detached main-sequence companion, because Roche geometry sets its area through the mass ratio and energy exchanged through the shared envelope keeps its surface brightness close to that of the primary.
 
By combining the flux ratio, line widths, and radial velocities, we built a test for CBs that uses neither a period nor a light curve. Most known CBs of our sample fall in a compact region of this period-free space, where most of the CBs that VSX and ASAS-SN missed should also lie. The 44 SB2s in this region are therefore candidates for RV follow-up that would enable period determination. The coadded spectra make the test possible even when the weaker spectrum is hard to measure in a single exposure. Coadding spectra leaves the typical velocity and rotation scales similar but can affect the rotation-based flux diagnostic (Section~\ref{sec:singles}), while sparse phase coverage and spherical templates for distorted stars affect the filling factors. For three of these candidates, TESS light curves let us test the CB interpretation directly. The fits favor contact in J141145 and J104048, while J230446 also admits a semi-detached fit. In all three, the model mass ratios and velocity amplitudes are close to the \mess{} values, so the period-free Wilson mass ratio holds up against full light-curve and RV models.
 
Our search for CBs does not require eclipses, whereas the photometric mass ratios of CBs are reliable mainly when the eclipses are total \citep{TerrellWilson}. With aligned, synchronous rotation, the projection factor cancels between the equatorial rotational and orbital speeds, so spectra alone can reveal contact when no light curve exists or when low inclination makes the brightness variations too weak to detect. The three modeled examples illustrate this: they are seen at low inclination and do not eclipse, which may be why VSX and ASAS-SN do not list them as CBs, yet their spectra alone made them promising CB candidates. Follow-up of our 44 candidates would establish how much large spectroscopic surveys can
enlarge the CB census.

A growing sample of confirmed CBs can also shed light on how they form and evolve, particularly through their companions. At least 42\% of bright CBs have a detected third star \citep{PribullaRucinski2006}, and even at projected separations of 1,000--10,000~au, companions are about three times as frequent around main-sequence CBs as around matched field stars \citep{HwangWide2020}.

Our spectra offer two routes to detect distant companions. A slow drift of the systemic velocity would reveal the reflex motion of the inner pair around an unseen or faint tertiary. A tertiary that contributes visible light could be found by refitting the \mess{} spectra with a third template, as TRICOR does for triple-lined spectra \citep{TRICOR}; spectroscopic searches have detected tertiaries that contribute only about 1\% of the light of a CB \citep{DAngelo2006}. Gaia adds two further routes: astrometry can reveal the orbit of the CB photocenter around the center of mass of the triple, or an acceleration when the outer period exceeds the observing span, and common parallaxes and proper motions can identify wide companions \citep{ElBadryWide2021}. Gaia DR4, released in December 2026, greatly strengthens both Gaia routes: it publishes epoch astrometry for all sources and epoch RVs for bright stars, and its astrometric solutions can flag unresolved triples \citep{GaiaDR4}.

These companions may also have helped bring the inner stars together. A distant third star can drive slow, large oscillations in the eccentricity of the inner orbit \citep{Kozai1962, Lidov1962, MazehShaham1979}. At high eccentricity, tides during close periastron passages remove orbital energy and shrink the inner orbit \citep{FabryckyTremaine2007}. The excess of very wide companions could also arise if the same star-forming conditions favor both close binaries and distant third stars, even when the third star plays little role in shrinking the inner orbit \citep{HwangWide2020}.

Mass transfer also reshapes the inner binary. The present secondary may have started as the more massive star and lost enough mass to reverse the mass ratio \citep{Stepien2006}. As mass transfer continues and the mass ratio decreases, the binary approaches the tidal instability that ends in a merger \citep{Rasio1995}. Long-term timing of the lowest-mass-ratio CBs could show how often they exhibit the sustained period decrease observed before the merger of V1309~Sco \citep{Tylenda}.

The dependence of the multiplicity of the CBs on their period and mass ratio can help further understanding of these fascinating objects. 

\begin{acknowledgments}

We thank the teams that build and operate the facilities and archives used in this study. The Guoshoujing Telescope (LAMOST) is a National Major Scientific Project built by the Chinese Academy of Sciences, funded by the National Development and Reform Commission, and operated and managed by the National Astronomical Observatories, Chinese Academy of Sciences. This paper includes data collected by the TESS mission and obtained from the Mikulski Archive for Space Telescopes (MAST). Funding for the TESS mission is provided by the NASA Science Mission Directorate. This work also uses the VSX and ASAS-SN variable-star catalogs.
\end{acknowledgments}

\noindent\textit{Data availability.} The \mess{} catalog tables are the machine-readable products of \citetalias{PaperI}. LAMOST spectroscopy, TESS photometry, and the variable-star classifications are available through their respective public archives.

\providecommand{\bibdoi}[1]{\ifcsname href\endcsname\href{https://doi.org/#1}{\ifcsname urlstyle\endcsname\urlstyle{same}\fi\nolinkurl{doi:#1}}\else doi:#1\fi}
\providecommand{\bibarxiv}[1]{\ifcsname href\endcsname\href{https://arxiv.org/abs/#1}{arXiv:#1}\else arXiv:#1\fi}
\ifdefined\bibsep\setlength{\bibsep}{0pt plus 0.3ex}\fi
\providecommand{\bibfont}{}\renewcommand{\bibfont}{\small\setlength{\emergencystretch}{1.5em}}

\apptablenumbers
\appendix
\section{Other SB2s in the known-contact-binaries box}\label{app:contact44}

\providecommand{\bfrow}{\bfseries\boldmath}
\noindent\begin{minipage}{\textwidth}
\centering

\captionof{table}{Coadded LAMOST measurements of the 44 SB2s in the known-CB
box (Section~\ref{sec:three}) with no CB classification in VSX or ASAS-SN.
The box also contains 28 of the 31 known CBs. Its limits on the three
quantities of Figure~\ref{fig:corner}, rounded outward to two significant digits, are
\mbox{$0.23 \leq \aM/\aS \leq 1.7$},
\mbox{$1.8 \leq f_1+f_2 \leq 4.9$}, and
\mbox{$0.54 \leq \aM/\aE \leq 2.1$}. The three systems modeled in Section~\ref{sec:three} are in bold.\label{tab:contact44}}
\small
\setlength{\tabcolsep}{3pt}
\renewcommand{\arraystretch}{0.87}
\begin{tabular*}{\linewidth}{@{\extracolsep{\fill}}lccccc@{}}
\hline\hline
LAMOST designation & $q$ & $\aM$ & $\aM/\aS$ & $f_1+f_2$ & $\aM/\aE$ \\
\hline
J004616.94$+$081034.7 & $0.698\pm0.023$ & $1.34\pm0.13$ & $0.602\pm0.064$ & $2.99\pm0.40$ & $1.86\pm0.19$ \\
J005904.61$+$090716.2 & $0.495\pm0.018$ & $0.773\pm0.077$ & $1.06\pm0.76$ & $2.6\pm1.2$ & $1.47\pm0.15$ \\
J025456.30$+$563242.3 & $0.718\pm0.050$ & $0.447\pm0.045$ & $0.63\pm0.27$ & $2.48\pm0.47$ & $0.605\pm0.072$ \\
J025752.43$+$564314.5 & $0.230\pm0.024$ & $0.295\pm0.051$ & $0.396\pm0.082$ & $3.35\pm0.18$ & $1.12\pm0.22$ \\
J032225.36$+$300732.6 & $0.631\pm0.032$ & $0.532\pm0.053$ & $1.55\pm0.54$ & $3.1\pm1.0$ & $0.810\pm0.089$ \\
J032231.56$+$285320.0 & $0.96\pm0.11$ & $1.53\pm0.15$ & $1.63\pm0.74$ & $2.46\pm0.69$ & $1.59\pm0.23$ \\
J034957.78$+$574115.7 & $0.413\pm0.029$ & $0.321\pm0.037$ & $0.451\pm0.073$ & $4.1\pm1.2$ & $0.718\pm0.095$ \\
J035435.75$+$260055.5 & $0.465\pm0.037$ & $0.325\pm0.032$ & $1.02\pm0.12$ & $2.55\pm0.49$ & $0.653\pm0.081$ \\
J040016.41$+$540120.2 & $0.832\pm0.036$ & $0.800\pm0.080$ & $1.49\pm0.17$ & $3.36\pm0.91$ & $0.95\pm0.10$ \\
J042730.81$+$510645.1 & $0.755\pm0.034$ & $0.930\pm0.093$ & $0.581\pm0.077$ & $3.97\pm0.21$ & $1.20\pm0.13$ \\
J043226.00$+$250631.9 & $0.664\pm0.029$ & $0.491\pm0.049$ & $0.96\pm0.35$ & $4.2\pm1.5$ & $0.713\pm0.077$ \\
J043240.74$+$233044.0 & $0.530\pm0.028$ & $0.624\pm0.062$ & $0.93\pm0.11$ & $4.85\pm0.25$ & $1.11\pm0.12$ \\
J043531.81$+$231718.7 & $0.675\pm0.069$ & $0.748\pm0.075$ & $0.488\pm0.099$ & $4.40\pm0.91$ & $1.07\pm0.15$ \\
J044454.54$+$271746.5 & $0.806\pm0.074$ & $1.05\pm0.10$ & $0.97\pm0.11$ & $4.07\pm0.20$ & $1.27\pm0.17$ \\
J045356.76$+$485457.1 & $0.965\pm0.017$ & $1.10\pm0.11$ & $1.41\pm0.18$ & $2.44\pm0.40$ & $1.14\pm0.12$ \\
J053433.01$-$005608.9 & $0.960\pm0.012$ & $0.992\pm0.099$ & $1.29\pm0.14$ & $2.598\pm0.055$ & $1.03\pm0.10$ \\
J054546.01$+$291629.0 & $0.851\pm0.051$ & $1.00\pm0.10$ & $0.844\pm0.089$ & $2.849\pm0.062$ & $1.16\pm0.13$ \\
J054718.83$+$292430.9 & $0.225\pm0.020$ & $0.321\pm0.050$ & $1.43\pm0.34$ & $4.73\pm0.78$ & $1.24\pm0.22$ \\
J055240.74$+$271442.4 & $0.981\pm0.051$ & $0.993\pm0.099$ & $0.66\pm0.11$ & $2.07\pm0.10$ & $1.01\pm0.11$ \\
J055254.70$+$270431.5 & $0.874\pm0.023$ & $0.846\pm0.085$ & $0.87\pm0.14$ & $3.03\pm0.14$ & $0.957\pm0.098$ \\
J055849.77$+$341602.1 & $0.978\pm0.025$ & $1.12\pm0.18$ & $0.40\pm0.10$ & $2.79\pm0.37$ & $1.14\pm0.19$ \\
J060202.65$+$283935.9 & $0.909\pm0.032$ & $0.842\pm0.084$ & $0.342\pm0.049$ & $3.91\pm0.95$ & $0.918\pm0.096$ \\
J060839.30$+$252946.4 & $0.863\pm0.050$ & $1.12\pm0.20$ & $0.43\pm0.11$ & $2.31\pm0.21$ & $1.28\pm0.24$ \\
J061815.26$+$175254.1 & $0.776\pm0.010$ & $0.696\pm0.070$ & $0.86\pm0.12$ & $2.24\pm0.12$ & $0.878\pm0.088$ \\
J061846.66$+$192345.8 & $0.688\pm0.034$ & $0.661\pm0.067$ & $1.28\pm0.18$ & $3.19\pm0.24$ & $0.93\pm0.10$ \\
J062009.54$+$171725.0 & $0.253\pm0.041$ & $0.529\pm0.053$ & $1.06\pm0.14$ & $2.52\pm0.11$ & $1.84\pm0.32$ \\
J063443.10$+$213831.0 & $0.829\pm0.058$ & $1.06\pm0.11$ & $0.99\pm0.33$ & $2.24\pm0.23$ & $1.25\pm0.15$ \\
J063519.51$+$241807.9 & $0.844\pm0.016$ & $0.95\pm0.51$ & $1.41\pm0.76$ & $2.191\pm0.039$ & $1.11\pm0.60$ \\
J064429.32$+$232523.8 & $0.785\pm0.010$ & $0.774\pm0.077$ & $0.95\pm0.11$ & $2.467\pm0.090$ & $0.965\pm0.097$ \\
J064455.16$+$232053.5 & $0.369\pm0.025$ & $0.474\pm0.047$ & $0.27\pm0.16$ & $2.23\pm0.58$ & $1.18\pm0.14$ \\
J064805.64$+$222005.3 & $0.978\pm0.022$ & $0.978\pm0.098$ & $0.8\pm1.0$ & $2.02\pm0.59$ & $1.00\pm0.10$ \\
J085541.43$+$213204.7 & $0.494\pm0.017$ & $0.451\pm0.045$ & $0.268\pm0.093$ & $2.26\pm0.61$ & $0.857\pm0.090$ \\
J090946.53$+$442346.9 & $0.851\pm0.056$ & $1.05\pm0.11$ & $0.34\pm0.14$ & $3.38\pm0.77$ & $1.22\pm0.14$ \\
\bfrow J104048.12$+$381156.0 & \bfrow $0.531\pm0.010$ & \bfrow $0.780\pm0.078$ & \bfrow $0.662\pm0.073$ & \bfrow $2.63\pm0.22$ & \bfrow $1.39\pm0.14$ \\
J113123.44$+$030340.7 & $0.970\pm0.020$ & $1.03\pm0.10$ & $0.59\pm0.17$ & $2.51\pm0.50$ & $1.06\pm0.11$ \\
J130419.12$+$561542.8 & $0.630\pm0.052$ & $0.781\pm0.078$ & $0.24\pm0.13$ & $1.88\pm0.64$ & $1.19\pm0.15$ \\
J134803.92$+$521152.2 & $0.582\pm0.088$ & $0.869\pm0.087$ & $0.64\pm0.62$ & $1.83\pm0.64$ & $1.42\pm0.24$ \\
\bfrow J141145.58$+$445925.8 & \bfrow $0.252\pm0.010$ & \bfrow $0.499\pm0.050$ & \bfrow $0.689\pm0.073$ & \bfrow $2.85\pm0.23$ & \bfrow $1.74\pm0.18$ \\
J155409.61$+$461435.9 & $0.578\pm0.039$ & $0.688\pm0.069$ & $0.51\pm0.26$ & $2.93\pm0.98$ & $1.14\pm0.13$ \\
J221321.68$+$301249.6 & $0.768\pm0.019$ & $0.88\pm0.18$ & $0.72\pm0.25$ & $2.26\pm0.57$ & $1.12\pm0.23$ \\
J221349.64$+$275933.9 & $0.770\pm0.074$ & $0.956\pm0.096$ & $0.60\pm0.11$ & $3.58\pm0.65$ & $1.21\pm0.16$ \\
J225254.66$+$361454.4 & $0.628\pm0.034$ & $0.676\pm0.068$ & $0.438\pm0.083$ & $4.08\pm0.42$ & $1.03\pm0.11$ \\
J225939.36$+$364358.3 & $0.536\pm0.010$ & $0.499\pm0.098$ & $1.53\pm0.36$ & $2.35\pm0.10$ & $0.88\pm0.17$ \\
\bfrow J230446.77$+$330337.1 & \bfrow $0.585\pm0.016$ & \bfrow $0.801\pm0.080$ & \bfrow $0.78\pm0.15$ & \bfrow $4.46\pm0.83$ & \bfrow $1.31\pm0.13$ \\
\hline
\end{tabular*}
\par\smallskip
\begin{minipage}{\linewidth}
\footnotesize
\textit{Note.} $q$ is the Wilson mass ratio and $\aM$ the red-arm flux ratio.
All values are dimensionless. The $1\sigma$ errors include floors of 0.01 in $q$,
10\% in $\aM$, and $1\,\unitv$ in each projected rotational velocity.
The error in $f_1+f_2$ accounts for the shared $q$ and sum of the estimated RV semi-amplitudes.
\end{minipage}
\end{minipage}\par

\end{document}